\documentclass[12pt,a4paper]{article}
\usepackage[text={16.5cm,23cm},centering]{geometry}
\usepackage{amsmath}
\usepackage{amsthm}
\usepackage{graphicx}
\usepackage{booktabs}
\usepackage[utf8]{inputenc}
\usepackage{tgtermes,tgheros,tgcursor}
\usepackage[varg]{newtxmath}
\usepackage{hyperref}
\hypersetup{%
 colorlinks=true,%
 linkcolor=blue,
 citecolor=blue,
}
\usepackage{xspace}
\usepackage{tcolorbox}

\numberwithin{equation}{section}

\newcommand{\del}{\partial}

\newcommand{\Zb}{\mathbb{Z}}

\newcommand{\Tcal}{\mathcal{T}}
\newcommand{\ty}[1]{$\mathrm{3TY}(\Zb_{#1}^{[1]})$}
\newcommand{\Mcal}{\mathcal{M}}
\newcommand{\U}{\mathrm{U}}
\newcommand{\xb}{\boldsymbol{x}}
\newcommand{\db}{\boldsymbol{d}}
\newcommand{\nb}{\boldsymbol{n}}
\newcommand{\yb}{\boldsymbol{y}}
\newcommand{\kb}{\boldsymbol{k}}
\newcommand{\zerob}{\boldsymbol{0}}
\newcommand{\ehat}{\hat{\boldsymbol{e}}}

\begin{document}
\begin{center}
  %% Preprint number
  \begin{flushright}
    OU-HET 1336
  \end{flushright}
  \vspace{8ex}
  %% Title
  {\Large \bfseries \boldmath Non-invertible Symmetries and Emergent Maxwell Theories in Four-Dimensional $\mathbb{Z}_N$ Lattice Gauge Theories}\\
  \vspace{4ex}
  % Author
  {\Large Satoshi Yamaguchi}\\
  \vspace{2ex}
  {\itshape Department of Physics, Graduate School of Science, %affiliation
  \\
  The University of Osaka, Toyonaka, Osaka 560-0043, Japan}\\
  \vspace{1ex}
  \begin{abstract}
We investigate the photon phase of four-dimensional $\mathbb{Z}_N$ lattice gauge theory with generalized plaquette actions.
At a self-dual point, the theory has a non-invertible duality symmetry. For $N\ge 4$, the theory is known to have a photon phase in which the low-energy effective theory is Maxwell theory.
If a self-dual point lies in this phase, the non-invertible symmetry fixes the Maxwell coupling.
We compute this coupling numerically for $N=4$ and find good overall agreement with the theoretical prediction.
  \end{abstract}
\end{center}

\vspace{4ex}
\section{Introduction}

Lattice field theory provides a standard way to define quantum field theories nonperturbatively. To obtain a quantum field theory with propagating degrees of freedom, one must find a gapless phase or a continuous phase transition in the lattice theory. It is therefore important to understand the phase structure of the lattice theory.

Four-dimensional $\Zb_N$ lattice gauge theories are simple to define but exhibit rich dynamics and a rich phase structure~\cite{Wegner:1971app,Wilson:1974sk,Creutz:1979zg,Ukawa:1979yv,Elitzur:1979uv,Alcaraz:1982xe,Fukugita:1982kk,Creutz:1982dn}.
In particular, $\Zb_N$ lattice gauge theories with $N\ge 4$ are known to have a photon phase in which the low-energy effective theory is Maxwell theory.
For $N\ge 5$, this phase occurs with the Wilson plaquette action~\cite{Creutz:1979zg,Ukawa:1979yv}.
For $N\ge 4$, the generalized plaquette action produces a photon phase over a range of couplings~\cite{Fukugita:1982kk,Creutz:1982dn,Giansiracusa:2025hfj}.
Photon phases of $\Zb_N$ lattice gauge theories have been discussed from various points of view~\cite{Frohlich:1982gf,Nguyen:2024ikq}.

Generalized symmetries~\cite{Gaiotto:2014kfa} are useful for exploring the phase structure.
For reviews, see Refs.~\cite{Shao:2023gho,Kaidi:2026urc}.
Non-invertible duality defects of codimension one have been constructed in four dimensions~\cite{Koide:2021zxj,Choi:2021kmx,Kaidi:2021xfk}.
$\Zb_N$ lattice gauge theories have long been known to exhibit a lattice duality~\cite{Wegner:1971app,Casher:1978iz,Creutz:1982dn,Fukugita:1982kk}.
The corresponding topological defects were constructed in Refs.~\cite{Koide:2021zxj,Choi:2021kmx,Yamaguchi:2026kyp}.

Maxwell theory also has non-invertible duality symmetries at specific values of the coupling constant~\cite{Choi:2021kmx,Choi:2022zal,Niro:2022ctq,Cordova:2023ent}.
Therefore, if a microscopic theory with a non-invertible duality symmetry flows to a Maxwell theory at low energies, this symmetry fixes the coupling constant.
Apte, C\'ordova, and Lam applied this argument to $\Zb_N$ lattice gauge theory with the Villain action. At the self-dual point in the photon phase, they obtained $e^2=2\pi/N$, or equivalently $\alpha=e^2/(4\pi)=1/(2N)$~\cite{Apte:2022xtu}.

In this paper, we extend this argument to generalized plaquette actions at self-dual points in the photon phase.
For $N=4$, we test the prediction $\alpha=1/8$ by measuring the Coulomb coefficient in Monte Carlo simulations at three points on the self-dual line.
At two of these points, the results agree with the prediction to within $0.5\%$. At the third, the fit over separations $r=4$--$7$ gives a value $2.6\%$ above the prediction.

We also find evidence of emergent topology in the spatial winding of Polyakov loops.
In $\Zb_N$ lattice gauge theory, there is no notion of topology since gauge configurations cannot be continuously deformed.
However, we observe that the emergent flux has the same value at all sampled times within each Monte Carlo history.
This is further evidence for the existence of the photon phase.

This paper is organized as follows. In Sec.~\ref{sec:latticephase}, we introduce the $\Zb_N$ lattice gauge theories and summarize their non-invertible symmetries.
We also review non-invertible symmetries of Maxwell theory and derive the resulting constraint on the coupling constant.
In Sec.~\ref{sec:numerical}, we test the predicted value of the Coulomb coupling and look for integer Maxwell flux in the phase of the Polyakov loop.
Section~\ref{sec:conclusion} summarizes and discusses our results.

\section{Photon phases of \texorpdfstring{$\Zb_N$}{ZN} lattice gauge theory}
\label{sec:latticephase}

\subsection{\texorpdfstring{$\Zb_N$}{ZN} lattice gauge theory}
We consider $\Zb_N$ lattice gauge theories with generalized plaquette actions~\cite{Drouffe:1978py,KorthalsAltes:1978tp,Fukugita:1982kk,Creutz:1982dn}. We follow the notation of Ref.~\cite{Yamaguchi:2026kyp}.
On a four-dimensional periodic hypercubic lattice with $V$ sites, the gauge field assigns
$a_{\ell}\in\Zb_N$ to each oriented link $\ell$, with $a_{-\ell}=-a_{\ell}$.
Under a gauge transformation, the link variable $a_{\ell}$ for link $\ell$ directed from $x$ to $y$ transforms as $a_{\ell}\mapsto a_{\ell}+\lambda_y-\lambda_x$ for site variables $\lambda_x\in\Zb_N$.
The plaquette flux
\begin{equation}
  f_p=\sum_{\ell\in\partial p}a_{\ell}\pmod N
\end{equation}
is gauge invariant because the site contributions cancel around the oriented boundary $\partial p$.

An even plaquette weight $w(f)=w(-f)$ assigns the same weight to either orientation of $p$.
The partition function is
\begin{equation}
  Z_w=\frac{1}{N^V}\sum_{\{a\}}\prod_p w(f_p),
\end{equation}
where $N^V$ is the gauge volume, the sum runs over all link configurations, and the product counts each plaquette once.
For positive weights, the action is $S[a]=-\sum_p\log w(f_p)$.

This theory is denoted by $\Tcal_{w}$.

\subsection{Non-invertible symmetry}
\label{sec:noninvertible}

We review the non-invertible duality symmetry of $\Tcal_w$ at self-dual weights~\cite{Yamaguchi:2026kyp}.
We use the standard pairing on $\Zb_N$, corresponding to $k=1$ in Ref.~\cite{Yamaguchi:2026kyp}.

The dual plaquette weight is the finite Fourier transform
\begin{equation}
  \tilde w(m)=\frac{1}{\sqrt{N}}\sum_{f\in\Zb_N} e^{2\pi i m f/N}\,w(f),
  \qquad m\in\Zb_N .
\end{equation}
Since $w$ is even, $\tilde w$ is also even, and a second Fourier transform recovers $w$.
It was shown in Refs.~\cite{Fukugita:1982kk,Creutz:1982dn} that $\Tcal_w$ and $\Tcal_{\tilde{w}}$ are thermodynamically equivalent. This equivalence generalizes the dualities in Refs.~\cite{Kramers:1941kn,Kramers:1941zz} and~\cite{Wegner:1971app,Casher:1978iz}.

The electric one-form center symmetry $\Zb_N^{[1]}$ shifts the link field by a flat $\Zb_N$ field.
Such a shift leaves each $f_p$ invariant but can change a Wilson loop winding around the lattice.
To gauge this symmetry, we replace $f_p$ by $f_p-b_p$ and sum over flat $\Zb_N$ two-form gauge fields $b$.
Lattice duality identifies the resulting theory, denoted by $\Tcal_w/\Zb_N^{[1]}$, with $\Tcal_{\tilde w}$ on the dual lattice.

When the weight is self-dual ($\tilde w=w$), this equivalence gives
\begin{equation}
  \Tcal_w\cong\Tcal_w/\Zb_N^{[1]} .
\end{equation}
Given this relation, we expect $\Tcal_{w}$ to have a non-invertible symmetry, as discussed in Refs.~\cite{Choi:2021kmx,Kaidi:2021xfk}.
The topological defects corresponding to this non-invertible symmetry were constructed in Ref.~\cite{Yamaguchi:2026kyp}.

We denote the symmetry generated by this duality defect and the center symmetry defects by \ty{N}.

\subsection{Maxwell theory}
\label{sec:maxwell}

The low-energy effective theory in the photon phase is Maxwell theory.
Following Ref.~\cite{Choi:2021kmx}, we review Maxwell theory and its non-invertible symmetry.

Let $A_{\mu}$ be the $\U(1)$ gauge field and define its field strength by $F_{\mu\nu}:=\del_{\mu}A_{\nu}-\del_{\nu}A_{\mu}$. We normalize the gauge transformation parameter $\lambda(x)$ so that $\lambda(x)\sim \lambda(x)+2\pi$. Under a gauge transformation, $A_{\mu}\mapsto A_{\mu}+\del_{\mu}\lambda$.

Maxwell theory has two parameters, the coupling constant $e^2$ and the theta angle $\theta$.
It is convenient to combine these parameters into a complex parameter $\tau:=\frac{\theta}{2\pi}+i\frac{2\pi}{e^2}$.
We set $\theta=0$ throughout this paper. The Euclidean action is then
\begin{align}
  S_{\tau}=\int d^4x \frac{1}{4e^2} F_{\mu\nu}F_{\mu\nu}.
\end{align}
We denote this Maxwell theory by $\Mcal_{\tau}$.

The electric center symmetry of $\Mcal_{\tau}$ is $\U(1)^{[1]}$.
Let us choose an integer $N>1$ and consider the subgroup $\Zb_N^{[1]} \subset \U(1)^{[1]}$.
Gauging $\Zb_N^{[1]}$ imposes the identification $\lambda(x)\sim\lambda(x)+2\pi/N$. Rescaling the field to $A'=NA$ restores the $2\pi$ periodicity of the gauge parameter and gives $e'^2=N^2e^2$. Thus,
\begin{align}
  \Mcal_{\tau}/\Zb_N^{[1]} \cong \Mcal_{\tau /N^2}.
  \label{gaugingZN}
\end{align}

Electromagnetic duality in Maxwell theory~\cite{Witten:1995gf} gives
\begin{align}
  \Mcal_{\tau}\cong \Mcal_{-1/\tau}.
  \label{elemagdual}
\end{align}

Combining Eqs.~\eqref{gaugingZN} and~\eqref{elemagdual}, we obtain the equivalence
\begin{align}
  \Mcal_{\tau}/\Zb_N^{[1]} \cong \Mcal_{-N^2/\tau}.
\end{align}
Thus, if $\tau = iN$, we obtain
\begin{align}
  \Mcal_{iN}/\Zb_N^{[1]} \cong \Mcal_{iN}.
\end{align}
This relation implies that $\Mcal_{iN}$ has the non-invertible symmetry \ty{N}. At $\tau=iN$, the coupling is $e^2=\frac{2\pi}{N}$, so the fine-structure constant is $\alpha:=\frac{e^2}{4\pi}=\frac{1}{2N}$.

\subsection{Theoretical prediction for the coupling constant}

Combining the results of Secs.~\ref{sec:noninvertible} and~\ref{sec:maxwell}, we can constrain the low-energy effective theory in the photon phase.

Suppose that $\Tcal_{w}$ is in the photon phase and that $w=\tilde{w}$.
Since $w=\tilde{w}$, the microscopic theory has the exact non-invertible symmetry \ty{N}.
In the photon phase, the low-energy effective theory is Maxwell theory.
The low-energy effective Maxwell theory must have the same \ty{N} symmetry as the microscopic theory.
This symmetry fixes the coupling constant at $\alpha=\frac{1}{2N}$.

We can summarize the prediction as follows.
\begin{tcolorbox}[colback=white]
If $\Tcal_{w}$ is in the photon phase and $w=\tilde{w}$, the coupling constant of the low-energy effective Maxwell theory is
\begin{align}
  \alpha = \frac{1}{2N}.
  \label{predictcoupling}
\end{align} 
\end{tcolorbox}

In the next section, we test this prediction using Monte Carlo simulations for $N=4$.

\section{Numerical study of the \texorpdfstring{$\Zb_4$}{Z4} photon phase}
\label{sec:numerical}

In this section, we study the $N=4$ case numerically.
If the self-dual $\Zb_4$ theory is in the photon phase, its non-invertible symmetry fixes the coupling constant at $\alpha=1/8$.
We test this prediction using Monte Carlo simulations.
The coupling $\alpha$ is the coefficient of the Coulomb potential between charges $+1$ and $-1$. We extract this coefficient from the Polyakov-loop two-point function.

\subsection{\texorpdfstring{$\Zb_4$}{Z4} lattice gauge theory}

Following Refs.~\cite{Fukugita:1982kk,Creutz:1982dn}, we write the plaquette weight $w$ of the $\Zb_4$ lattice gauge theory as
\begin{equation}
  w(f)=\exp\!\left[K_1\cos(\pi f/2)+K_2\cos(\pi f)\right],
  \quad f \in \Zb_4=\{0,1,2,3\}.
  \label{z4action}
\end{equation}
When $K_2=0$, the action reduces to the Wilson plaquette action~\cite{Wilson:1974sk}. In this parametrization, the self-duality condition $w=\tilde{w}$ takes the form
\begin{equation}
  e^{2K_2}\sinh K_1=1.
  \label{eq:selfdual-line}
\end{equation}

The confining, Higgs, and photon phases meet at a triple point on the self-dual line \eqref{eq:selfdual-line}~\cite{Fukugita:1982kk,Creutz:1982dn}.
Fukugita et al.~\cite{Fukugita:1982kk} estimated its location to be $K_1=K_*\simeq 1.14$.
Along the self-dual line, the theory is in the photon phase for $K_1>K_*$.

We measure the Coulomb coefficient at three points on this line, $K_1=1.2,\,1.5,\,2.0$.
Of these, $K_1=1.2$ is closest to the triple point.
At $K_1=1.5$, we also study the flux through the time--space planes.

\subsection{Measurement of the Coulomb coefficient}
\label{sec:polyakov}

A Polyakov loop $P(\xb)$ traces the path of a unit charge once around the Euclidean time direction at spatial position $\xb$. On a periodic $N_s^3\times N_t$ lattice, the loop and its correlator with an oppositely oriented loop are given by
\begin{equation}
  P(\xb)=\exp\left(\frac{2\pi i}{4}\sum_{t=0}^{N_t-1}a_{\ell_4(\xb,t)}\right),\qquad
  C(\db)=\big\langle P(\xb)P(\xb+\db)^*\big\rangle .
  \label{eq:polyakov-pair}
\end{equation}
Here $a_{\ell} \in \Zb_4$ is the variable assigned to link $\ell$, and $\ell_4(\xb,t)$ is the link directed from the site $(\xb,t)$ to $(\xb,t+1)$.
The average runs over spatial origins and gauge configurations.

The $\Zb_4^{[1]}$ center charge of $P$ fixes its Maxwell electric charge modulo four, $q\equiv 1\pmod{4}$.
We match $P$ at long distances to the charge-one Maxwell Polyakov loop.
The winding measured in nonzero-flux backgrounds at $K_1=1.5$ supports this identification (Sec.~\ref{sec:flux}).

In lattice units, $-N_t^{-1}\log|C(\db)|$ gives the separation dependence of the free energy of the static charge pair. In infinite space, the Coulomb potential for this pair is $E(r)=E_0-\alpha/r$, where $r:=|\db|$.
On the torus, the Maxwell prediction in a sector of fixed flux is
\begin{equation}
  C_{\nb}(\db)
    = B \exp\!\left[4\pi N_t\alpha\,G_{N_s}(\db)\right]
        \exp\!\left[-\frac{2\pi i}{N_s}\,\nb\cdot\db\right].
  \label{eq:polyakov-maxwell}
\end{equation}
The spatial lattice Green function $G_{N_s}$ accounts for the periodic images of the charges. In lattice units, $G_{N_s}(\db)$ approaches $1/(4\pi r)$ for $1\ll r=|\db|\ll N_s$.
The first exponential then gives the attractive potential $-\alpha/r$, and $B$ absorbs the line self-energies.
The second exponential is the phase due to the integer fluxes $\nb=(n_{14},n_{24},n_{34})$ through the three time--space planes.
If a simulation samples several flux sectors, averaging their phases can also change the magnitude of the correlator.

To measure the coupling, we start four Monte Carlo histories at each value of $K_1$ with $a_{\ell}=0$ on every link and evolve them using independent random-number streams.
For each history, we assume zero time--space flux ($\nb=\zerob$) and fit Eq.~\eqref{eq:polyakov-maxwell} jointly to the real and imaginary parts of $C(r\ehat_j)$ along all three spatial axes, with $B$ and $\alpha$ as free parameters. Here $\ehat_j$ ($j=1,2,3$) is the unit vector in the $j$ direction.
Our primary fits on the $16^4$ lattice ($N_s=N_t=16$) use $r=4$--$7$ in lattice units. Varying the separation distinguishes the Coulomb term from the constant normalization.
At each $K_1$, we average the four fitted values of $\alpha$ to obtain the finite-distance estimate $\alpha_{\mathrm{eff}}$.

\begin{table}[htbp]
  \centering
  \caption{Coulomb coefficient on the $16^4$ lattice at separations $r=4$--$7$ in lattice units. The prediction is $1/8=0.125$ at all three couplings. The digits in parentheses give the standard error estimated from the scatter among the four cold-start histories.}
  \label{tab:alpha16}
  \begin{tabular}{cc}
    \toprule
    $K_1$ & $\alpha_{\mathrm{eff}}$ \\
    \midrule
    1.2 & $0.12830(57)$ \\
    1.5 & $0.12507(67)$ \\
    2.0 & $0.12439(71)$ \\
    \bottomrule
  \end{tabular}
\end{table}

\begin{figure}[htbp]
  \centering
  \includegraphics[width=0.82\linewidth]{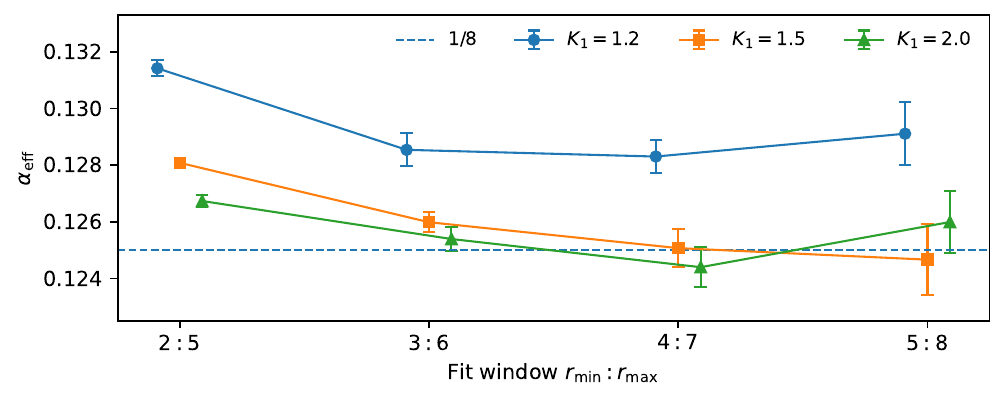}
  \caption{Coulomb coefficient extracted on the $16^4$ lattice over four overlapping ranges of charge separations in lattice units. The dashed line is the symmetry prediction $\alpha=1/8$. The error bars show one standard error of the mean over four histories.}
  \label{fig:polyakov16}
\end{figure}

For $r=4$--$7$ (Table~\ref{tab:alpha16}), the relative deviations of $\alpha_{\mathrm{eff}}$ from $1/8$ are $(+0.05\pm0.54)\%$ at $K_1=1.5$ and $(-0.48\pm0.57)\%$ at $K_1=2.0$, where the uncertainties are standard errors estimated from the four histories.
Including the shortest separations raises the fitted coefficient at all three couplings (Fig.~\ref{fig:polyakov16}). At $K_1=1.5$ and $2.0$, the prediction lies within one standard error of the fitted coefficient for each of the two ranges with the largest separations.

At $K_1=1.2$, we predict the correlator at eight off-axis displacements using the values of $B$ and $\alpha$ fitted to the axial data at $r=4$--$7$ in each history.
The residuals show no systematic shift across the four histories, consistent with the Coulomb form at the separations tested.
The fitted coefficient $\alpha_{\mathrm{eff}}$ exceeds $1/8$ by $(2.64\pm0.46)\%$ at $r=4$--$7$ and remains above $1/8$ at $r=5$--$8$, where it is $0.1291(11)$.
This excess may reflect finite-distance corrections near the triple point.

At $K_1=1.5$, the larger $20^4$ lattice ($N_s=N_t=20$) gives $\alpha_{\mathrm{eff}}=0.1246(10)$ at $r=6$--$9$, again consistent with $1/8$.
The first and second halves of these histories give $0.1213(21)$ and $0.1279(12)$, respectively. This variation with Monte Carlo time limits the precision of the comparison between volumes. On both lattices, the quoted errors measure the scatter among histories and can miss a bias shared by all cold starts.
Appendices~\ref{app:torus}--\ref{app:volume} give the derivation of the torus correlator and details of the simulations and fits.

\subsection{Emergent topological invariant}
\label{sec:flux}

Compact Maxwell theory on a four-torus has six integer fluxes, $n_{\mu\nu}=\frac{1}{2\pi}\int dx_{\mu}\, dx_{\nu}\, F_{\mu\nu}$ (no sum over $\mu$ or $\nu$).
These quantities are topological in the sense that they are invariant under continuous deformations of the gauge field.

In $\Zb_N$ lattice gauge theory, there is no notion of a smooth deformation of a gauge configuration and hence no corresponding topological invariant.
In the photon phase, however, one might expect a topologically invariant flux to emerge because the low-energy effective theory is Maxwell theory.
We indeed observe emergent flux. In each Monte Carlo history, the measured flux is the same at all sampled times.

Determining this flux is important for extracting the Coulomb coefficient.
The flux enters the Polyakov-loop two-point function through the phase factor in Eq.~\eqref{eq:polyakov-maxwell}.
We can therefore also use this two-point function to probe the flux.

We study this emergent flux in a separate set of four Monte Carlo histories on the $16^4$ lattice at $K_1=1.5$. One history has a hot start, another has a cold start, and the remaining two start with opposite spatial patterns in $P$.
We first determine the flux from the gauge field. For a rough lattice field, the sum of the oriented plaquette angles can differ by multiples of $2\pi$ between parallel planes. To extract a global flux, we embed the $\Zb_4$ links as phases in $\U(1)$ and smooth them by gradient flow~\cite{Luscher:2010iy,Campos:2019kgw,Ejiri:2023jcn}. To check that the result does not depend on the choice of flow, we use two flow actions: the Wilson plaquette action and a variant with an additional double-angle plaquette term (see Appendix~\ref{app:flow}).
We sum the smoothed plaquette angles, each taken in $(-\pi,\pi]$, over a plane and divide by $2\pi$~\cite{Luscher:1998du}. We require that all parallel planes give the same integer and that the net flux out of each elementary cube vanish.

At a smoothing radius of one box length, both flow actions give the same six integers for each of the 132 saved configurations.
All purely spatial fluxes vanish. The time--space flux vector is $\nb=(0,0,0)$ throughout the hot- and cold-start histories. The flux vector is $\nb=(-1,+1,0)$ in one patterned history and $\nb=(+1,-1,0)$ in the other.

We then determine the winding from the spatial Fourier modes of the Polyakov-loop field measured before flow. To reduce noise in this measurement, we use the conditional mean of each temporal link over its four allowed values with the surrounding links held fixed. In units of $2\pi/N_s$, the wave vector of the strongest mode equals $\nb$ on all 128 configurations for which the loop field was saved.
In particular, reversing the pattern reverses both the measured flux and the winding of the unflowed loop. Their agreement identifies a long-distance signature of compact Maxwell theory in the microscopic loop observable.
The smoothing probes the flux on the scale of the whole box. At all sampled times, each history retains the flux associated with its initial configuration. These measurements therefore identify the observed backgrounds but leave their equilibrium probabilities undetermined. Appendix~\ref{app:flow} describes the flow and stability checks.

\section{Conclusions and discussion}
\label{sec:conclusion}

We have argued that if a $\Zb_N$ lattice gauge theory with a generalized plaquette action is self-dual and in the photon phase, its non-invertible symmetry \ty{N} fixes the coupling constant of the emergent Maxwell theory at $\alpha=1/(2N)$.

We tested this prediction numerically in the $\Zb_4$ theory at three points on the self-dual line.
At $K_1=1.5$ and $2.0$, the Coulomb coefficient obtained from charge-one Polyakov loops on the $16^4$ lattice agrees with $1/8$ to within $0.5\%$. At $K_1=1.5$, the fits to the full histories on the $20^4$ lattice agree with the $16^4$ result.
At $K_1=1.2$, the coefficient lies $2.6\%$ above $1/8$.
Near the phase boundary, the accessible separations may be too short for Maxwell behavior to emerge.

Using gradient flow, we also found that long-lived spatial patterns of Polyakov loops in separate Monte Carlo histories are consistent with integer time--space fluxes of the emergent Maxwell theory.

Partial gauging also gives access to other rational Maxwell couplings.
Consider a self-dual point in the photon phase and write $N=N_eN_m$.
Gauging the electric $\Zb_{N_m}^{[1]}$ subgroup sends $\tau=iN$ to $\tau'=iN/N_m^2=iN_e/N_m$ by Eq.~\eqref{gaugingZN}, so the resulting theory has $\alpha'=N_m/(2N_e)$.
Maxwell theory at such rational values of the coupling also has non-invertible symmetries~\cite{Niro:2022ctq}.
When $\gcd(N_e,N_m)=1$, gauging the residual electric $\Zb_{N_e}^{[1]}$ and emergent magnetic $\Zb_{N_m}^{[1]}$ symmetries together and then applying electromagnetic duality gives the Maxwell self-duality of Ref.~\cite{Cordova:2023ent}.

An open question is whether an interacting conformal field theory describes the triple point where the confining, Higgs, and photon phases meet (see Sec.~G of the Supplemental Material of Ref.~\cite{Giansiracusa:2025hfj}).
At $K_1=1.2$, near the triple point, we observe a short-distance deviation from the Maxwell prediction that motivates a more detailed study.

The emergent topology observed here also warrants further study. One question is whether methods developed for measurements at fixed topology~\cite{Aoki:2007ka} can be used to study observables at nonzero $\theta$.

\subsection*{Acknowledgments}
I would like to thank Hidenori Fukaya, Naoto Kan, Kimyeong Lee, Pierluigi Niro, Tetsuya Onogi, Qiaoyin Pan, Akio Tomiya, Hossein Yavartanoo, and Ryo Yokokura for helpful discussions and comments.
Conversations at the KEK Theory Workshop 2026 also helped me complete this work.
I am grateful for the hospitality of the Yau Mathematical Sciences Center at Tsinghua University and the Beijing Institute of Mathematical Sciences and Applications, where I carried out part of this research.
Some of the numerical calculations were carried out on Heian at YITP in Kyoto University.
This work was supported in part by JSPS KAKENHI Grant Number JP26K07086.

\appendix
\section{Polyakov loops at fixed flux on a torus}
\label{app:torus}

We derive Eq.~\eqref{eq:polyakov-maxwell} on a periodic $N_s^3\times N_t$ lattice with unit spacing, labeling sites by $x=(\xb,t)$.
We match the charge-one line in Eq.~\eqref{eq:polyakov-pair} to $W_1(\gamma)=\exp(i\oint_\gamma A)$ and compute its correlator in Maxwell theory with the Gaussian lattice action $S=(2e^2)^{-1}\sum_{x,\mu<\nu}F_{\mu\nu}(x)^2$.
In a background with time--space fluxes $\nb=(n_{14},n_{24},n_{34})$, we write $F=F^{(\nb)}+\mathrm{d}\,\delta A$, where $F^{(\nb)}_{j4}=2\pi n_{j4}/(N_sN_t)$ and $\delta A$ is periodic. The cross term vanishes when we sum the lattice differences.
The phase of the background holonomy changes by $2\pi\,\nb\cdot\db/N_s$ between $\xb$ and $\xb+\db$.
Complex conjugation of the second loop reverses the sign of this phase in the correlator.

For the fluctuations, let $\varphi(\xb)=\sum_t \delta A_4(\xb,t)$ and remove the spatially uniform mode, which cancels in the neutral pair.
The sum over time selects $k_4=0$, so $\langle\varphi(\xb)\varphi(\yb)\rangle=N_t e^2 G_{N_s}(\xb-\yb)$, where the spatial Green function is
\begin{equation}
  G_{N_s}(\db)=\frac{1}{N_s^3}\sum_{\kb\ne\zerob}
       \frac{\cos(\kb\cdot\db)}{4\sum_{j=1}^3\sin^2(k_j/2)},
       \qquad k_j=\frac{2\pi m_j}{N_s},\quad m_j=0,\ldots,N_s-1 .
\end{equation}
Gaussian averaging yields
\begin{equation}
  \left\langle e^{i[\varphi(\xb)-\varphi(\xb+\db)]}\right\rangle
  =\exp\!\left[-N_t e^2\bigl(G_{N_s}(\zerob)-G_{N_s}(\db)\bigr)\right].
\end{equation}
Multiplying by the background phase and using $e^2=4\pi\alpha$, we obtain the fixed-flux correlator in Eq.~\eqref{eq:polyakov-maxwell}.
For a bare Gaussian line, $B=\exp[-N_t e^2 G_{N_s}(\zerob)]$. The microscopic Polyakov loop admits an additional distance-independent normalization, which we absorb into the fitted value of $B$.

\section{Simulation parameters, estimators, and statistical checks}
\label{app:statistics}

To measure the coupling at each value of $K_1$ on the $16^4$ lattice, we generate four histories using independent random-number streams and the same cold start, $a_\ell=0$.
Each sweep updates every link using the exact four-state heat-bath algorithm. We discard 32,768 warmup sweeps and measure correlators every 16 sweeps during the next 131,072 sweeps.
At $K_1=1.5$ on the $20^4$ lattice, each of the four cold-start histories begins with 65,536 warmup sweeps followed by two consecutive production periods of 131,072 sweeps each.

To construct the multihit estimator~\cite{Parisi:1983hm}, we use the $\U(1)$-valued link variable $U_\ell:=e^{2\pi i a_\ell/4}$ and hold all links except the one labeled $\ell$ fixed. Let $f_p(b)$ denote the flux through $p$ when $a_\ell=b\in\Zb_4$. The conditional mean of $U_\ell$ is
\begin{equation}
  M_\ell=
  \frac{\sum_{b\in\Zb_4} e^{2\pi i b/4}\prod_{p\ni\ell}w(f_p(b))}
       {\sum_{b\in\Zb_4}\prod_{p\ni\ell}w(f_p(b))}.
\end{equation}
Whenever no plaquette contains two of the selected links, their joint conditional probability factorizes. Replacing each temporal link in both Polyakov loops by its conditional mean $M_\ell$ thus preserves the expectation value of their product. The factorization condition holds for axial separations $r\geq2$ and for all the off-axis displacements used here.

For each history $s$, let $y_s$ collect the real and imaginary parts of $C(r\ehat_j)$ in all three spatial directions, and let $h(B,\alpha)$ collect the corresponding values predicted by Eq.~\eqref{eq:polyakov-maxwell} at $\nb=\zerob$. We minimize
\begin{equation}
  Q_s(B,\alpha)=[y_s-h(B,\alpha)]^{T}\widehat\Sigma_{s}^{-1}[y_s-h(B,\alpha)],
  \qquad B>0,\quad \alpha>0 .
\end{equation}
We construct the covariance matrix $\widehat\Sigma_s$ from the unbinned sample covariance divided by the number of measurements, with a shrinkage parameter of $0.1$ and a relative eigenvalue floor of $10^{-12}$. To estimate the sampling error, we repeat the fit on 1,999 block-bootstrap samples, resampling all distances, directions, and fit windows jointly. We vary the block length from 512 to 8,192 sweeps, using 2,048 sweeps for the primary estimate.

Let $\alpha_s$ denote the fitted value of $\alpha$ for history $s$. The estimate and its standard error reported in Table~\ref{tab:alpha16} are
\begin{equation}
  \alpha_{\mathrm{eff}}=\frac{1}{4}\sum_{s=1}^4\alpha_s,\qquad
  \sigma_{\alpha_{\mathrm{eff}}}=\left[\frac{1}{12}\sum_{s=1}^4(\alpha_s-\alpha_{\mathrm{eff}})^2\right]^{1/2}.
\end{equation}

\begin{table}[htbp]
  \centering
  \caption{Fits for individual histories on the $16^4$ lattice at $r=4$--$7$. The numbers in parentheses give the within-history block-bootstrap errors; for $K_1=1.5$ and $2.0$, these are taken from separate single-coupling bootstrap analyses. The standard errors in Table~\ref{tab:alpha16} are based on the scatter among the four central values in each column.}
  \label{tab:histories16}
  \begin{tabular}{cccc}
    \toprule
    History & $K_1=1.2$ & $K_1=1.5$ & $K_1=2.0$ \\
    \midrule
    1 & $0.1290(13)$ & $0.1255(13)$ & $0.1224(13)$ \\
    2 & $0.1285(14)$ & $0.1257(12)$ & $0.1255(13)$ \\
    3 & $0.1290(17)$ & $0.1260(14)$ & $0.1243(13)$ \\
    4 & $0.1266(15)$ & $0.1231(13)$ & $0.1254(11)$ \\
    \bottomrule
  \end{tabular}
\end{table}

\begin{figure}[htbp]
  \centering
  \includegraphics[width=0.86\linewidth]{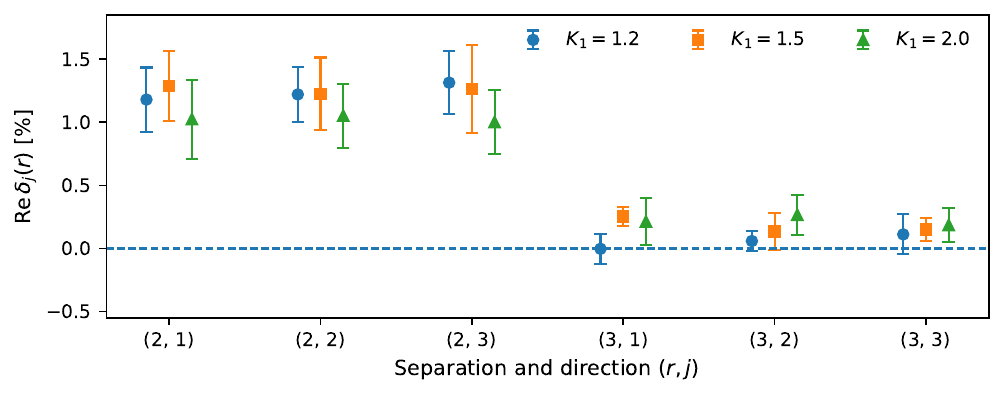}
  \caption{Real part of the relative residual $\delta_j(r)=C(r\ehat_j)/C_{\zerob}^{\mathrm{fit}}(r\ehat_j)-1$ (in percent) at separations $r=2$ and $3$ along each spatial direction $j=1,2,3$, outside the $r=4$--$7$ fit window on the $16^4$ lattice. Points show the mean over the four histories, and error bars give between-history standard errors.}
  \label{fig:shortdistance16}
\end{figure}

Table~\ref{tab:histories16} gives the individual estimates from the four histories for the $r=4$--$7$ fit window. Pairing the fits within each history, we find that shifting the reference window to $r=2$--$5$ increases the fitted coupling by $0.00312(50)$, $0.00301(67)$, and $0.00234(53)$ at $K_1=1.2$, $1.5$, and $2.0$, respectively.
Figure~\ref{fig:shortdistance16} compares the $r=4$--$7$ fits with the measured correlators at the shorter separations $r=2$ and $3$ through the relative residual $\delta_j(r):=C(r\ehat_j)/C_{\zerob}^{\mathrm{fit}}(r\ehat_j)-1$, where $C_{\zerob}^{\mathrm{fit}}$ denotes the fitted zero-flux Maxwell correlator in each history. At $r=2$, the real parts of the measured correlators exceed the fitted Maxwell values by about $1\%$ at all three couplings.

To test the spatial dependence away from the axes, we use the $r=4$--$7$ fit at $K_1=1.2$ to predict the correlator at the displacements $(3,3,0)$, $(4,3,0)$, $(3,4,0)$, $(4,4,0)$, $(5,3,0)$, $(3,5,0)$, $(4,0,3)$, and $(0,4,3)$.
At these eight displacements, we find no discrepancy common to all four histories. In a further test, we exchange the winding and separation directions. The paired changes in $\alpha_{\mathrm{eff}}$ are $-0.00062(76)$, $-0.0002(12)$, and $0.00069(54)$, in increasing order of $K_1$.

\section{Volume and time dependence on the larger lattice}
\label{app:volume}

Table~\ref{tab:periods20} gives the results on the $20^4$ lattice at $K_1=1.5$ for each fit window and Monte Carlo time period. To obtain the full-history estimate, we average the correlators over both periods within each history and repeat the fit.

\begin{table}[htbp]
  \centering
  \caption{Fitted values of $\alpha_{\mathrm{eff}}$ on the $20^4$ lattice. Each period contains 131,072 production sweeps per history. The numbers in parentheses give the between-history standard errors.}
  \label{tab:periods20}
  \begin{tabular}{cccc}
    \toprule
    $r_{\min}$--$r_{\max}$ & First period & Second period & Full history \\
    \midrule
    4--7 & $0.12404(33)$  & $0.12617(38)$  & $0.12512(29)$ \\
    5--8 & $0.1242(13)$ & $0.12593(38)$  & $0.12507(53)$ \\
    6--9 & $0.1213(21)$ & $0.1279(12)$ & $0.1246(10)$ \\
    7--9 & $0.1210(49)$ & $0.1244(20)$ & $0.1228(20)$ \\
    \bottomrule
  \end{tabular}
\end{table}

Relative to the $16^4$ result at $r=4$--$7$, the full-history estimates on the $20^4$ lattice differ by $0.00000(86)$ for $r=5$--$8$ and $-0.0004(12)$ for $r=6$--$9$. The first comparison uses similar fractional separations $r/N_s$ on the two lattices. The second comparison probes longer separations in lattice units, at which the coupling is harder to determine precisely.

\begin{figure}[htbp]
  \centering
  \includegraphics[width=0.84\linewidth]{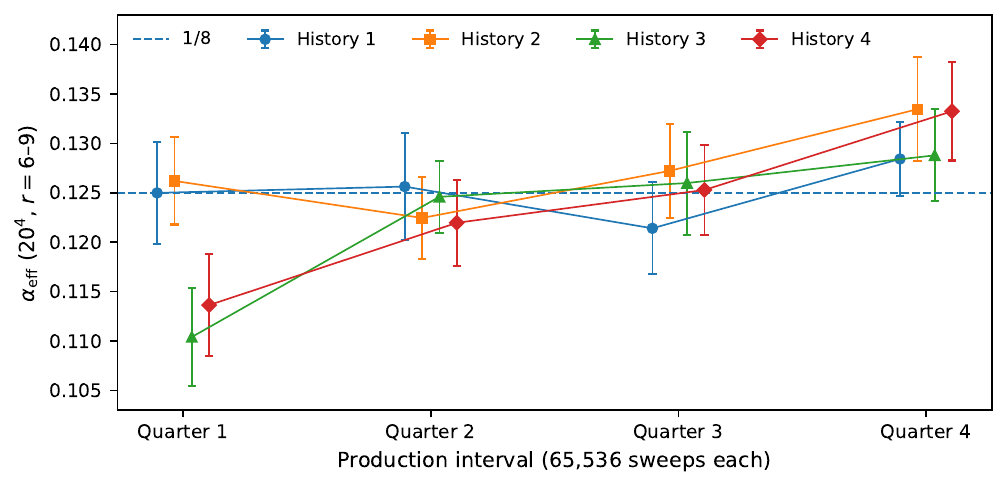}
  \caption{Monte Carlo time dependence of $\alpha_{\mathrm{eff}}$ on the $20^4$ lattice at $K_1=1.5$ for $r=6$--$9$.
  The four intervals are consecutive quarters of production in each history, with 65,536 sweeps per quarter. Error bars are within-history block-bootstrap standard errors.}
  \label{fig:alpha20}
\end{figure}

From the third to the fourth quarter of production (Fig.~\ref{fig:alpha20}), the estimate for $r=6$--$9$ rises in all four histories. The mean paired increase is $0.00601$ with a between-history standard error of $0.00113$. Using a finite-lag covariance estimate that accounts for time correlations across the quarter boundary, we obtain a within-history noise estimate of $0.00334$ for the same mean increase. The two lattices also differ in winding length and in the separations used in the fits, so this comparison alone cannot isolate a finite-volume correction.

\section{Checks on the integer flux assignment}
\label{app:flow}

For the flux measurement, we use the four histories on the $16^4$ lattice at $K_1=1.5$ described in Sec.~\ref{sec:flux}.
Each history contributes one configuration at sweep $100{,}000+2{,}048q$ for each $q=0,\ldots,32$, giving 132 saved configurations.

We embed the $\Zb_4$ links in $\U(1)$ and evolve their phases by compact gradient flow~\cite{Luscher:2010iy,Campos:2019kgw,Ejiri:2023jcn}.
We write the flowed links as $U_\ell(t_{\mathrm{f}})=e^{i\vartheta_\ell(t_{\mathrm{f}})}$ with $U_\ell(0)=e^{2\pi i a_\ell/4}$, and let $\phi_p=\operatorname{Arg}U_p\in(-\pi,\pi]$, where $U_p=\prod_{\ell\in\partial p}U_\ell$ is the oriented plaquette product. The two flow actions are
\begin{equation}
  S_c=\sum_p\left[(1-c)(1-\cos\phi_p)+\frac{c}{4}(1-\cos 2\phi_p)\right],
  \qquad c=0,\ \frac14 .
\end{equation}
Both have the same quadratic term, and $c=0$ gives Wilson flow.
We integrate the flow equation $d\vartheta_\ell/dt_{\mathrm{f}}=-\partial S_c/\partial\vartheta_\ell$ using the fourth-order Runge--Kutta method with step doubling.
The maximum step size is $0.05$, and the tolerance for the local angular error is
$10^{-8}$ radians. The finer runs in Table~\ref{tab:flux-checks} use
$0.025$ and $10^{-9}$ radians, respectively.

For each orientation $\mu\nu$, we evaluate the geometrical flux~\cite{Luscher:1998du}
\begin{equation}
  n_{\mu\nu}(x_\perp)=\frac{1}{2\pi}\sum_{x_\mu,x_\nu}\phi_{\mu\nu}(x)
\end{equation}
on all 256 parallel two-tori of the $16^4$ lattice. Here $\phi_{\mu\nu}(x)$ denotes $\phi_p$ for the plaquette $p$ based at the site $x$ and spanned by the positive $\mu$ and $\nu$ directions, and $x_\perp$ denotes the two coordinates orthogonal to the $\mu\nu$ plane. We also evaluate the integer
\begin{equation}
  m_{\mu\nu\rho}(x)=\frac{1}{2\pi}
  \bigl[\Delta_\mu\phi_{\nu\rho}(x)-\Delta_\nu\phi_{\mu\rho}(x)
        +\Delta_\rho\phi_{\mu\nu}(x)\bigr]
\end{equation}
on every elementary cube. Here $\Delta_\mu$ is the forward difference operator.
After division by $2\pi$,
each plane sum and each cube sum must lie within $10^{-8}$ of an integer.
For each orientation, all parallel planes must give the same integer. Every cube
must have $m_{\mu\nu\rho}=0$, and $\pi-\max_p|\phi_p|$ must exceed
$10^{-3}$. At $t_{\mathrm{f}}=32$, the estimated smoothing radius, $\sqrt{8t_{\mathrm{f}}}=16$
in lattice units, equals the linear size of the box. All 132 Wilson-flow fields at
this time also satisfy the stronger bound $\max_p|\phi_p|<\pi/3-10^{-3}$.

\begin{figure}[htbp]
  \centering
  \includegraphics[width=0.84\linewidth]{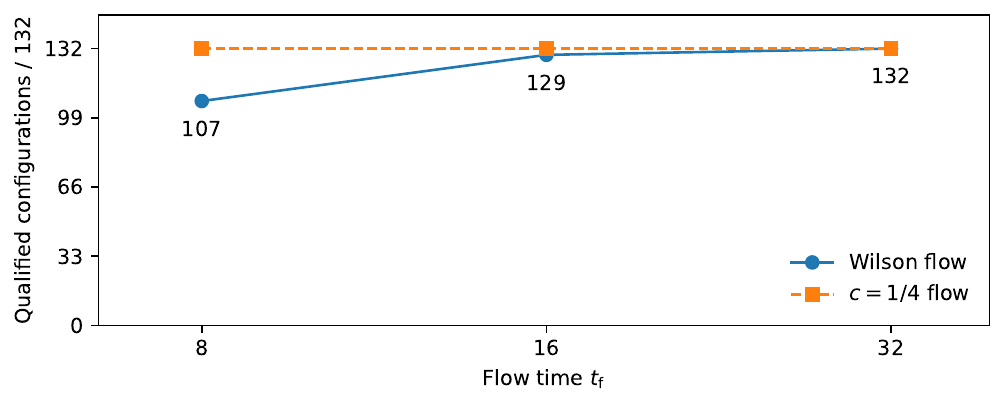}
  \caption{Number of saved configurations (out of 132) that satisfy the flux assignment criteria for all six orientations, as a function of flow time $t_{\mathrm{f}}$ in lattice units. Both flows start from the same links.}
  \label{fig:flux-flow}
\end{figure}

We count a plateau when the flux tensor remains defined and constant over
at least three consecutive positive output times spanning at least a factor of four.
The same criteria must hold at the endpoints of every accepted integration
step in the interval, with no recorded branch crossing.
Figure~\ref{fig:flux-flow} gives the number of configurations that satisfy the assignment criteria at each flow time for each action.
For each of the 132 configurations, the two flows give the same flux tensor at $t_{\mathrm{f}}=32$ (Table~\ref{tab:flux-checks}).
Under Wilson flow, 107 configurations have a plateau on $[8,32]$, and 104 of these satisfy the stronger angle bound throughout. For the other 25 configurations, the remaining flow interval is too short to establish a plateau.

\begin{table}[htbp]
  \centering
  \caption{Sensitivity of the six integer flux assignments at $t_{\mathrm{f}}=32$ to the choice of flow action, integration settings, and perturbations of the initial links.
  The last column gives the number of comparisons in which all six components agree, followed by the total number of comparisons.
  Some original configurations appear in more than one row.}
  \label{tab:flux-checks}
  \begin{tabular}{lrr}
    \toprule
    Comparison & Original configurations & Agreement \\
    \midrule
    Wilson flow and $c=\frac14$ flow       & 132 & $132/132$ \\
    Wilson flow, standard and finer integration     & 40  & $40/40$ \\
    $c=\frac14$ flow, standard and finer integration    & 20  & $20/20$ \\
    Wilson flow from perturbed and original links & 8   & $96/96$ \\
    \bottomrule
  \end{tabular}
\end{table}

For the perturbation test, we multiply the initial links by
$e^{i\delta\eta_\ell}$. For each perturbation amplitude ($\delta=10^{-8},10^{-6},10^{-4}$),
we use four random seeds to generate uniformly distributed values $\eta_\ell\in[-1,1)$.
The unflowed multihit $P$ fields are available for $q=1,\ldots,32$,
allowing us to compare the dominant Fourier mode with the measured flux on 128 configurations.
A transition to another flux sector and a return to the original sector between successive
saved configurations would go undetected in this comparison.

\bibliographystyle{utphys}
\bibliography{ref}
\end{document}